\pdfoutput=1
\documentclass[12pt]{article}
\usepackage[T1]{fontenc}
\usepackage[utf8]{inputenc}
\usepackage[english]{babel}
\usepackage{amsmath}
\usepackage{amssymb}
\usepackage{graphicx}
\usepackage{booktabs}
\usepackage{array}
\newcolumntype{L}[1]{>{\raggedright\arraybackslash}p{#1}}
\usepackage[tmargin=1.3in, bmargin=1.3in, lmargin=1.0in, rmargin=1.0in]{geometry}
\usepackage{natbib}
\setcitestyle{authoryear,open={(},close={)}}
\usepackage{url}
\usepackage{xcolor}
\usepackage{hyperref}

\newcommand{\nbFacteurs}{23}
\newcommand{\anneeDebut}{2013}
\newcommand{\anneeFin}{2018}
\newcommand{\cibleLmax}{7.57}
\newcommand{\relaxFCL}{60}

\newcommand{\nbChemins}{2000}
\newcommand{\longueurFCL}{4000}
\newcommand{\lagMax}{50}
\newcommand{\lmaxDataSzero}{10.1}
\newcommand{\lmaxFCLSzero}{10.7}

\newcommand{\lmaxDataSone}{8.16}
\newcommand{\lmaxFCLSone}{8.35}

\newcommand{\lmaxDataStwo}{1.60}
\newcommand{\lmaxFCLStwo}{1.39}
\newcommand{\lmaxWishartStwo}{1.72}
\newcommand{\lmaxWFStwo}{2.20}
\newcommand{\lmaxGSStwo}{2.51}
\newcommand{\lmaxKacStwo}{2.49}
\newcommand{\lmaxSDEStwo}{2.26}
\newcommand{\paramFCL}{0.0877}
\newcommand{\rangFCL}{1.2}
\newcommand{\paramWishart}{0.0656}
\newcommand{\rangWishart}{4.5}
\newcommand{\paramWF}{0.00119}
\newcommand{\rangWF}{5.3}
\newcommand{\paramGS}{0.0198}
\newcommand{\rangGS}{2.8}
\newcommand{\paramKac}{0.109}
\newcommand{\rangKac}{4.1}
\newcommand{\paramSDE}{0.0257}
\newcommand{\rangSDE}{3.1}
\newcommand{\kWF}{8.51}
\newcommand{\aWF}{0.9}

\newcommand{\meilleurModele}{Stochastic FCL}
\newcommand{\secondModele}{Gram-Schmidt walk}
\newcommand{\rangSecond}{2.8}

\newcommand{\CC}{\boldsymbol{C}}
\newcommand{\SSS}{\boldsymbol{S}}
\newcommand{\OO}{\boldsymbol{O}}
\newcommand{\hh}{\boldsymbol{h}}
\newcommand{\gam}{\boldsymbol{\gamma}}
\newcommand{\lmax}{|\lambda|_{\max}}
\newcommand{\CorrCov}{\mathrm{CorrCov}}
\newcommand{\Id}{\boldsymbol{I}}

\title{Diffusion of the correlation matrix of stock returns:\\ empirical patterns and a model driven by the volatility of risk factors}

\author{Sebastien Valeyre\thanks{Machina Capital, Paris, France, and Valeyre
Research, Cannes, France. E-mail: sv@valeyreresearch.com}}
\date{}

\begin{document}
\maketitle

\begin{abstract}
Measuring how the correlation matrix of stock returns changes over time is
difficult, because the changes of the true matrix are hidden by measurement
noise. We use five-minute returns and reduce the matrix of 500 stocks to 23
market-neutral risk factors built from financial information, which makes it
possible to measure the increments of the matrix. We characterise them by two
patterns: the growth with the time lag of their largest eigenvalue, and the
distribution of their eigenvalues. We consider a model in which only the
volatilities of the risk factors are stochastic, a stochastic volatility model
with constant correlations applied to the factors instead of the assets.
Because the factors are not orthogonal, this is sufficient to make the
eigenvectors diffuse: the leading eigenvectors are invested, at each date, in
the factors that are the most volatile at that date. We compare this model
with five standard models, based on Wishart processes, on the Wright--Fisher
diffusion and on random walks on rotation matrices. Each model is calibrated
on a single parameter, and the models are judged on the quantities that were
not used in the calibration. The model driven by the factor
volatilities is the closest to the measurements.
\end{abstract}



\section{Introduction}

The correlation matrix of stock returns is not constant, but measuring how it
moves is difficult: the diffusion of the true, or population, matrix is hidden
by the noise of its measurement \citep{Laloux99,Bun17}. \citet{Allez12} show
that the leading empirical eigenvector oscillates around the population one,
with an angle that depends on the ratio of the second eigenvalue to the first
and on the ratio of the size of the matrix to the number of independent
returns per instrument. The same reasoning applies to the other eigenvectors,
which are measured with more and more noise as the eigenvalues get closer to
their neighbours, so that the eigenvectors associated with small eigenvalues
are not well defined.

\citet{Valeyre19} introduced a method that uses financial information to
filter this noise: the correlation matrix of single stocks is reduced to 24
risk factors, 23 of which are market neutral, which reproduce the leading
eigenvalues orthogonal to the market mode and their dynamics. We exclude the
market mode from the analysis, since the first eigenvector, with its large
eigenvalue, is less noisy and less random, and we work in the market-neutral
subspace. When the reduced matrix is estimated from five-minute returns, its
weekly variations can be measured properly. This makes it possible to test,
for the first time to our knowledge, how well the standard models of a
stochastic covariance matrix reproduce the statistics of the observed
variations. The same idea, cleaning the correlation matrix with information
that does not come from the sample, has since been formulated as a general
estimator and applied to a cross-asset universe \citep{Valeyre2026MaxVar},
and the loadings of the stocks on the factors have been found to be linear in
the rank of the stock according to the characteristic
\citep{Valeyre2026FactorRank}.

The Wishart process is the main tool for modelling the dynamics of a
covariance matrix. It can be seen as the square of a matrix of Brownian
motions or, in its stationary version, of a matrix of Ornstein--Uhlenbeck
processes. \citet{Bru91} derived the stochastic equation of its eigenvalues,
which repel each other as in the Brownian model of \citet{Dyson62}; for large
matrices their distribution follows the law of \citet{Marchenko67}. Motivated
by the pricing of multi-asset options and by default intensities,
\citet{Cuchiero11} analysed affine processes on positive semidefinite
matrices, of which the Wishart process is the extension of the Feller
diffusion to several dimensions. \citet{Gourieroux2007} introduced a
mean-reverting term and thus extended the process of \citet{Cox1985}, which
is widely used for interest rates and volatilities, to matrices; this gives a
description of the risk of a portfolio that accounts for changes in
correlations. In the same way, \citet{Fonseca2008} extended to several assets
the model of \citet{Heston1993}, in which the variance follows such a process,
in order to price basket options.

In econometrics, time-varying correlations are usually described by
multivariate GARCH models, such as the dynamic conditional correlation model
of \citet{Engle02}, or by multivariate stochastic volatility models
\citep{Harvey94}; we come back to them in Section~\ref{diffusionofFCL}.

Other stochastic matrices are well documented. \citet{Ahdida13} studied a
mean-reverting process on correlation matrices based on the Wright--Fisher
diffusion. Many algorithms generate random walks on the set of rotation
matrices, which can describe directly the diffusion of the eigenvectors; the
walk of \citet{Kac1959} is an efficient example, but it has no mean reversion,
so that the matrix eventually loses any link with its initial value. Gaussian
matrices have also been studied extensively: the eigenvalues of a symmetric
Gaussian matrix follow the semicircle law of \citet{Wigner58}. This point
matters here. If the increments of a correlation matrix were well described by
a Gaussian matrix, the distribution of their eigenvalues would be close to
the semicircle law.

This paper revisits and extends Chapter~5, ``The model of diffusion of
correlations between securities'', of the doctoral thesis of the author \citep{Valeyre19these}, which
was written with Stanislav Kuperstein \citep{Valeyre19ch5}. The patterns, the
model and the alternative models were introduced there. The measurements are
redone here, and the calibration of all the models on a single parameter, the
quantitative criteria, the analysis of the eigenvalues of the increments and
the relation to the existing models are new. The contributions of this paper
are the following.
\begin{enumerate}
\item We define and measure two patterns of the diffusion of the correlation
matrix: the largest eigenvalue, in absolute value, of its increments as a
function of the time lag, and the distribution of the eigenvalues of these
increments (Section~\ref{pattern}).
\item We consider a simple model, in which the diffusion is driven only by
the volatilities of non-orthogonal risk factors
(Section~\ref{diffusionofFCL}). The equation of the model is that of a
multivariate stochastic volatility model with constant correlations; what is
new is its application to economically meaningful factors and the test of the
eigenvector diffusion that it implies.
\item We compare this model with five standard models from the literature.
Each model is calibrated on a single parameter, on the same target, and the
models are ranked by their distance to the measurements on the quantities that
were not used in the calibration (Sections~\ref{protocol}
and~\ref{Mainstream}).
\end{enumerate}

\section{Empirical diffusion patterns}
\label{pattern}

\subsection{A proxy of the correlation matrix of single stocks}

\citet{Valeyre19} proposed a practical way of filtering the noise of the
correlation matrix of single stocks, denoted by $\CC(t)$: its size is reduced
from 500 or more stocks to 24 risk factors that reproduce the largest
eigenvalues and their dynamics. These factors are the ``fundamental
maximum-variance market-neutral'' portfolios, whose construction is optimised
to capture the empirical eigenvalues as well as possible. Two properties of
this reduction, established elsewhere, matter here. First, the loadings of
the stocks on the factor associated with a characteristic are, for most
characteristics, linear in the rank of the stock according to this
characteristic \citep{Valeyre2026FactorRank}, which justifies the rank-based
construction of the factors. Second, the reduction of the matrix to
predefined maximum-variance portfolios, formulated as a general cleaning
method under the name of Maximum Variance estimator, removes a larger part of
the measurement noise than the rotationally invariant estimators of random
matrix theory, which correct the eigenvalues but not the eigenvectors
\citep{Valeyre2026MaxVar}.

We use the same data and the same factors as \citet{Valeyre19}: the 500 most
liquid US stocks from 2013 to 2018, and the $K=23$ market-neutral factors that
are the most common in the literature (dividend yield, capitalisation,
volume to capitalisation, short-term reversal, momentum, beta, leverage, sales
to price, book to price, cash to price, price to earnings, growth of earnings,
sensitivity to the euro/dollar exchange rate, sensitivity to the ten-year
rate, energy, finance, information technology, utilities, consumer, industry,
pharmacy, consumer discretionary versus staples, and real estate). The market
mode is excluded.

Instead of the large and noisy matrix $\CC(t)$, we analyse the diffusion of
its proxy, the reduced matrix $\CC_p(t)$ introduced in Eq.~(25) of
\citet{Valeyre19},
\begin{equation}
\label{Creduit}
\CC_p(t)=\gam^{-\frac{1}{2}}(t)\, \hh(t)\, \gam^{-\frac{1}{2}}(t) ,
\end{equation}
where $\hh(t)$ is the covariance matrix of the returns of the $K$ factors and
$\gam(t)$ the matrix of the overlaps between their positions. Both are
conditional, i.e., time-dependent, matrices: one matrix $\hh(t)$ and one
matrix $\gam(t)$ are estimated for each trading day $t$ from five-minute
returns, with exponential moving averages whose period is five days, following
\citet{Valeyre19}; the estimation is described in Appendix~\ref{estimation}.
There is thus one reduced matrix $\CC_p(t)$ per day, and no average over the
sample is involved: what is studied in this paper is the variation of these
daily matrices from one day to another. \citet{Valeyre19} argue that the
leading eigenvalues of $\CC_p(t)$ are very close to the leading empirical
eigenvalues of the correlation matrix of single stocks estimated in the same
way, and that their dynamics are well reproduced. The matrix $\CC_p(t)$ is
therefore a good proxy of $\CC(t)$.

\subsection{Definition of the patterns}
\label{patternspe}

The diffusion of the eigenvalues of the correlation matrix is well documented;
we focus on the diffusion of the eigenvectors. \citet{Allez12} describe the
stability of the subspace spanned by successive eigenvectors through the
overlap between the new subspace and the old one, but they assume that the
population matrix is constant and that the diffusion of the empirical
eigenvectors comes from measurement noise only.

Let $\OO(t)$ be the matrix of the eigenvectors of $\CC_p(t)$, and
$\Omega(t)=\OO^{\mathrm{T}}(t)\,\CC_p(t)\,\OO(t)$ the diagonal matrix of its
eigenvalues. They can be interpreted as the constrained and filtered
eigenvectors and eigenvalues of the large correlation matrix of single
stocks. We consider three measures of the increment of the matrix over a time
lag $\tau$, all expressed in the basis of the initial eigenvectors $\OO(t)$:
\begin{eqnarray}
\label{measure1}
\SSS^0 (t, \tau) &=& \OO^{\mathrm{T}}(t) \left[ \CC_p (t+\tau) - \CC_p (t) \right] \OO (t) , \\
\label{measure2}
\SSS^1 (t, \tau) &=& \left(\frac{\Omega(t)}{\Omega(t+\tau)}\right)^{\frac{1}{2}} \OO^{\mathrm{T}}(t)\, \CC_p (t+\tau)\, \OO (t) \left(\frac{\Omega(t)}{\Omega(t+\tau)}\right)^{\frac{1}{2}} - \Omega(t) , \\
\label{measure3}
\SSS^2 (t, \tau) &=& \CorrCov\left[ \OO^{\mathrm{T}}(t)\, \CC_p (t+\tau)\, \OO (t) \right] - \Id ,
\end{eqnarray}
where the ratio of diagonal matrices is taken element by element and
$\CorrCov(\boldsymbol{M})_{ij}=M_{ij}/\sqrt{M_{ii}M_{jj}}$ is the correlation
matrix associated with a covariance matrix $\boldsymbol{M}$. The matrix
$\SSS^0$ is the raw increment. In $\SSS^1$, the effect of the change of the
eigenvalues between $t$ and $t+\tau$ is reduced, so that the measure is
sensitive to the diffusion of the eigenvectors and not to that of the
eigenvalues. In $\SSS^2$, the eigenvalues $\Omega(t)$ no longer weight the
eigenvectors: all of them, leading or not, have the same weight.

These three matrices quantify whether the old eigenvectors $\OO(t)$ are still
close to the new ones $\OO(t+\tau)$: they measure how the portfolios that were
eigenvectors at time $t$ become correlated with one another as time elapses.
Measuring directly a distance between old and new eigenvectors would not make
sense, because the eigenvectors associated with small eigenvalues are close to
chaotic and change abruptly with $\tau$, whereas the eigenvalues of the
matrices $\SSS$ are empirically continuous in $\tau$. The eigenvalues of
$\SSS^0(t,\tau)$ are those of $\CC_p(t+\tau)-\CC_p(t)$, i.e., of the increment
of the cleaned correlation matrix. Those of $\SSS^2(t,\tau)$ are the
eigenvalues of the change of the correlations between the portfolios that
were eigenvectors at time $t$. The matrix $\SSS^2$ is of particular interest:
it is homogeneous, and if it were close to a symmetric Gaussian matrix, the
distribution of its eigenvalues would look like a deformed semicircle,
without tails.

For each of the three matrices, we measure two patterns.
\begin{itemize}
\item $\lmax(\tau)$ is the largest eigenvalue, in absolute value, of
$\SSS(t,\tau)$, averaged over $t$. Its growth with $\tau$ describes how the
portfolios that were eigenvectors become more and more correlated. It
converges to an asymptotic value for large $\tau$, with a certain relaxation
time.
\item $\rho_\tau(\lambda)$ is the distribution of all the eigenvalues of
$\SSS(t,\tau)$ over the dates $t$. The largest eigenvalue is not sufficient:
it matters to know whether a change of correlations can be extreme and
localised on a single direction, i.e., whether $\rho_\tau(\lambda)$ has
tails, and whether these tails merely reflect the distribution of the
eigenvalues of the correlation matrix or a more specific phenomenon. This is
why the distribution is measured for $\SSS^0$, $\SSS^1$ and $\SSS^2$.
\end{itemize}

\subsection{What the eigenvalues of an increment mean}
\label{meaning}

The eigenvalues of an increment have a direct financial meaning. Let
$\boldsymbol{w}$ be a portfolio of the $K$ factors, of unit norm, written in
the basis of the eigenvectors at time $t$. The quantity
$\boldsymbol{w}^{\mathrm{T}}\SSS^0(t,\tau)\,\boldsymbol{w}$ is the change of the
variance of this portfolio between $t$ and $t+\tau$. The eigenvalues of
$\SSS^0(t,\tau)$ are the stationary values of this change, and its
eigenvectors are the portfolios for which they are reached: the largest
eigenvalue is the largest increase of variance undergone by any portfolio, and
the smallest one is the largest decrease. The pattern $\lmax(\tau)$ thus
measures the worst case. It does not tell how the change of the matrix is
distributed among the directions, and this is what the whole set of
eigenvalues adds.

Two extreme cases help to read the distribution $\rho_\tau(\lambda)$. If all
the elements of the matrix receive small independent shocks, the change is
spread over all the directions: the eigenvalues of the increment have
comparable sizes, and their distribution is bounded, without a peak at zero
and without tails; for Gaussian shocks it is the semicircle law. If, on the
contrary, the change is concentrated on a few portfolios, for instance because
the volatility of one or two factors has moved, the increment has a low rank:
most of its eigenvalues are close to zero and a few are large. The
distribution is then peaked at zero and has long tails. A convenient summary
is the effective number of directions that carry the increment,
\begin{equation}
\label{neff}
N_{\mathrm{eff}}(t,\tau)=\frac{\left(\sum_{k}|\lambda_k|\right)^2}{\sum_{k}\lambda_k^2} ,
\end{equation}
where the $\lambda_k$ are the eigenvalues of the increment. It is equal to $1$
when a single direction carries the whole change, and to about $0.72\,K$,
i.e., $16.6$ for $K=23$, for a Gaussian matrix.

Heavy tails of $\rho_\tau(\lambda)$ therefore do not mean, by themselves, that
the correlations jump in time: the distribution pools all the dates and all
the directions at a given time lag. They mean that the changes are very
unequal from one direction to another, i.e., localised on a small number of
portfolios. Abrupt changes in time would show in the dependence on $\tau$,
with tails already fully developed at the shortest lags.

For the normalised increment the reading is the following. The portfolios that
were eigenvectors at time $t$ were uncorrelated at that time, and the
eigenvalues of $\SSS^2(t,\tau)$ are those of their correlation matrix at
$t+\tau$, minus one. A positive eigenvalue $\lambda$ corresponds to a
combination of these formerly uncorrelated portfolios whose variance is
$1+\lambda$ times what it would be if they had remained uncorrelated: a new
common factor has emerged among them, and the diversification between them is
partly lost. The eigenvalues are bounded from below by $-1$, which would
correspond to a combination that has become riskless, and their sum is zero.
A few large positive eigenvalues must therefore be compensated by many small
negative ones, which makes the distribution asymmetric.

\section{A diffusion model driven by the factor correlation levels}
\label{diffusionofFCL}

The factor correlation level (FCL) of factor $i$, introduced by
\citet{Valeyre19}, is
\begin{equation}
\label{fcl}
\lambda^0_i(t)=\frac{h_{ii}(t)}{\gamma_{ii}(t)} .
\end{equation}
It is the conditional variance of the returns of the normalised factor, and,
like $\hh(t)$ and $\gam(t)$, it is measured every day. It is
also the weighted average of the eigenvalues of the correlation matrix of
single stocks, with weights given by the squares of the projections of the
eigenvectors on the factor. Each market-neutral factor is built with the
maximum-variance formula (Eqs.~(43) and~(54) of \citealp{Valeyre19}, with
$\nu=1$), which optimises the FCL and reproduces well the empirical
eigenvalues and their dynamics.

Let $\bar\lambda^0_i$ be the unconditional FCL of factor $i$ and
\begin{equation}
\label{log}
x_i(t)= \ln\left(\frac{\lambda^0_i(t)}{\bar\lambda^0_i} \right) .
\end{equation}
According to \citet{Valeyre19}, the $x_i$ are well described by independent
Ornstein--Uhlenbeck processes,
\begin{equation}
\label{OU}
\mathrm{d} x_i(t) = - \alpha\, x_i(t)\, \mathrm{d} t + \sigma\, \mathrm{d} B_i(t) ,
\end{equation}
where $\sigma$ is the volatility and $1/\alpha$ the relaxation time. The
relaxation time is read on the normalised variogram of \citet{Grebenkov14},
defined in Appendix~\ref{vario}. Figure~\ref{fig:RegVarRho} shows the
normalised variogram of the daily FCL of each factor, together with the
variogram of an Ornstein--Uhlenbeck process with $1/\alpha=\relaxFCL$ days.
The measured variograms rise above $1$ between $5$ and about
$20$ days, which is the signature of the moving averages of the estimation,
and then decrease. For most factors they decrease faster than the curve of a
process with a relaxation time of $\relaxFCL$ days, which suggests a shorter
relaxation time. In what follows the relaxation time is fixed to
$1/\alpha=\relaxFCL$ days.

\begin{figure}[t]
\begin{center}
\includegraphics[width=0.62\textwidth]{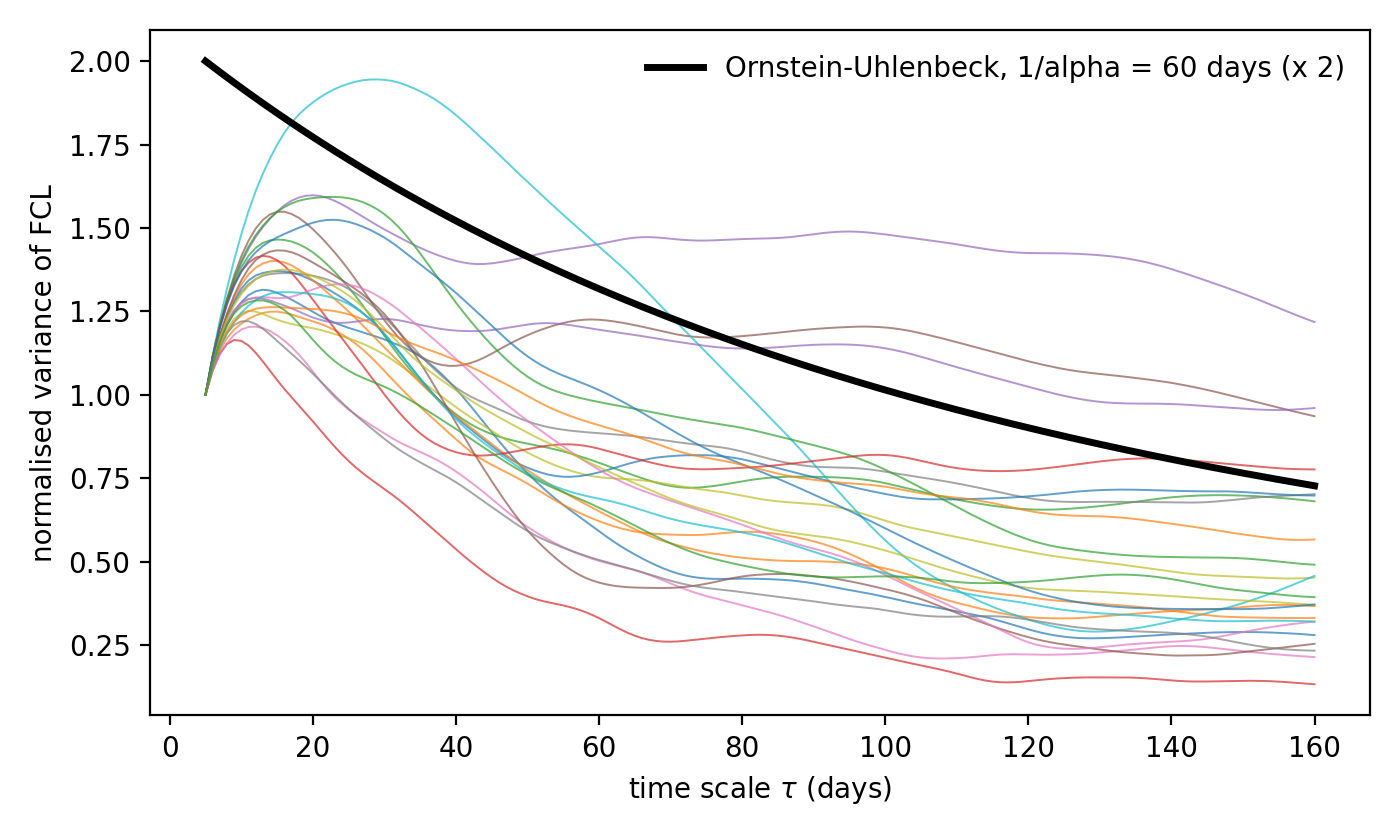}
\end{center}
\caption{Normalised variogram of the daily FCL: variance of the variation of
the FCL of a factor over a time scale $\tau$, normalised as in
Eq.~(\ref{variogram}) with a reference time scale of five days, as a function
of $\tau$ in days. The FCL are estimated every day from five-minute returns
over \anneeDebut--\anneeFin. Each thin curve corresponds to a risk factor. Thick
line: theoretical variogram of an Ornstein--Uhlenbeck process with
$1/\alpha=\relaxFCL$ days, multiplied by 2 as a guide to the eye.}
\label{fig:RegVarRho}
\end{figure}

In the model, the correlation matrix diffuses only through the FCL:
\begin{equation}
\label{model}
\CC^{\mathrm{sim}}_p(t)= \boldsymbol{D}(t)^{\frac{1}{2}}\; \CC_{p0}\; \boldsymbol{D}(t)^{\frac{1}{2}} ,
\qquad
\boldsymbol{D}(t)=\mathrm{diag}\left(e^{x_1(t)},\ldots,e^{x_K(t)}\right) ,
\end{equation}
where $\CC_{p0}=\langle\CC_p(t)\rangle$ is the unconditional matrix, taken as
the average of the daily matrices $\CC_p(t)$ over the sample (this average is
used only to set the simulations, not in the measurements), and the
$x_1(t),\ldots,x_K(t)$ are independent processes simulated with
Eq.~(\ref{OU}). The FCL thus play the role of stochastic volatilities for the
$K$ risk factors, and Eq.~(\ref{model}) reproduces the heteroscedasticity of
the correlation matrix. The model has two parameters, $\sigma$ and
$1/\alpha$. The details of the simulation are given in
Appendix~\ref{Csim}.

The key ingredient is that the factors are not orthogonal:
$\CC_{p0}$ is not diagonal. Rescaling the variances of
correlated factors therefore changes not only the eigenvalues of the matrix
but also its eigenvectors. The leading eigenvectors are invested, at each
date, in the factors that are the most volatile at that date, and they
diffuse because the most volatile factors keep changing.

\paragraph{Relation to existing models} The structure of
Eq.~(\ref{model}) is well known. A covariance matrix written as the product
of a constant correlation matrix by time-dependent volatilities is the
constant conditional correlation model of \citet{Bollerslev90}, and, when the
logarithms of the variances follow autoregressive processes, the multivariate
stochastic volatility model of \citet{Harvey94}. The difference lies in the
objects to which the equation is applied. Applied to the assets, it makes
their correlations constant. Applied, as here, to a small number of
non-orthogonal risk factors, it makes the correlations between the assets,
and the eigenvectors of their matrix, vary in time. This mechanism is that of
the generalised orthogonal GARCH model of \citet{vanderWeide02}, in which the
returns are a fixed, non-orthogonal mixture of components with independent
volatilities. When the mixture is orthogonal, as in the orthogonal GARCH
model of \citet{Alexander01}, the eigenvectors are fixed; this is the case
discussed in Appendix~\ref{sec:fixed}.

The same structure is used outside finance. In signal processing, the blind
separation of non-stationary sources assumes a fixed mixing matrix and
sources whose variances change in time \citep{Matsuoka95,Pham01}: the
covariance matrices measured at different dates then have different
eigenvectors, and it is this property that makes the mixing matrix
identifiable. In multivariate statistics, the opposite assumption, fixed
eigenvectors with varying eigenvalues, is the common principal component
model of \citet{Flury84}.

The contribution of this paper is therefore not the equation itself. It is
the choice of the mixture, given by risk factors built from financial
information rather than estimated as latent components, the definition of
statistics that isolate the diffusion of the eigenvectors, and the finding
that this simple mechanism is sufficient to reproduce them.

\section{Calibration and comparison of the models}
\label{protocol}

\subsection{The models}

The model of Eq.~(\ref{model}), called the stochastic-FCL model below, is
compared with five standard models of a stochastic covariance or correlation
matrix:
\begin{itemize}
\item a Wishart process;
\item the mean-reverting Wright--Fisher diffusion on correlation matrices of
\citet{Ahdida13};
\item three mean-reverting random walks on rotation matrices, which describe
directly the diffusion of the eigenvectors: a walk based on the Gram--Schmidt
orthogonalisation, a walk based on that of \citet{Kac1959} with a drift
towards the identity, and a stochastic differential equation on rotations.
\end{itemize}
These models, and the way in which they are simulated, are described in
Appendix~\ref{altmodels}. The classical model with stochastic eigenvalues and
fixed eigenvectors, which has no eigenvector diffusion at all, is discussed
there as well.

\subsection{Calibration on a single parameter}

To put the models on an equal footing, each of them is given one free
parameter, which sets the speed of the diffusion; all the other parameters are
fixed in advance (Table~\ref{tab:params}). The free parameter is adjusted so
that the average over the time lags $\tau=1,\ldots,\lagMax$ days of the largest
eigenvalue $\lmax(\tau)$ of the raw increment $\SSS^0$ is equal to its
measured value, $\cibleLmax$. All the models are thus calibrated on the same
single number.

\begin{table}[t]
\centering
\small
\begin{tabular}{L{3.0cm}L{3.9cm}cL{5.2cm}}
\toprule
Model & Calibrated parameter & Value & Fixed parameters \\
\midrule
Stochastic FCL & volatility $\sigma$ of $x_i$ & \paramFCL & $1/\alpha=\relaxFCL$ days \\
Wishart & volatility $\sigma$ & \paramWishart & $L=30$ \\
Wright--Fisher & process time per day & \paramWF & $(k,a)=(\kWF,\aWF)$ \\
Gram--Schmidt walk & noise amplitude $\epsilon$ & \paramGS & drift $\mu=0.01$ \\
Kac walk with drift & rotation angle $\theta$ & \paramKac & 15 rotations and 10 reversions per day, $g=0.2$ \\
SDE on rotations & noise amplitude $\epsilon$ & \paramSDE & drift $\mu=0.02$ \\
\bottomrule
\end{tabular}
\caption{Parameter calibrated for each model, its calibrated value, and the
parameters that are fixed in advance. The calibration target is the same for
all the models: the average over $\tau=1,\ldots,\lagMax$ days of $\lmax(\tau)$
for $\SSS^0$.}
\label{tab:params}
\end{table}

\subsection{Criteria}

The models are then judged on quantities that were not used in the
calibration:
\begin{itemize}
\item the shape of $\lmax(\tau)$ for $\SSS^0$, and the level and the shape of
$\lmax(\tau)$ for $\SSS^1$ and $\SSS^2$, measured by the root mean square
difference between the simulated and the measured curves, divided by the
average of the measured curve;
\item the distributions $\rho_\tau(\lambda)$ of the eigenvalues of $\SSS^0$,
$\SSS^1$ and $\SSS^2$ for $\tau=1$, $10$ and $30$ days, measured by the
Kolmogorov--Smirnov distance between the simulated and the measured samples of
eigenvalues. This distance is $0$ for identical distributions and $1$ for
disjoint ones.
\end{itemize}
The models are ranked from 1 to 6 on each of these twelve criteria, and on the
nine Kolmogorov--Smirnov distances recomputed after rescaling the two samples
to unit variance, which compare the shapes of the distributions only. The mean
rank summarises the comparison.

The stochastic-FCL model is simulated as a single series of $\longueurFCL$
days, which is analysed exactly as the data. The other models are simulated on
$\nbChemins$ independent paths of $\lagMax$ days, which start from the diagonal
matrix $\Omega_0$ of the unconditional eigenvalues, taken as the averages over
time of the eigenvalues of the measured reduced matrix
(Table~\ref{fig:constrainedeigenvalues}). Two remarks apply to the increment
$\SSS^1$. For the walks on rotation matrices, the eigenvalues of the matrix do
not change, so that $\SSS^1$ is identical to $\SSS^0$: these models cannot
produce a difference between the two increments. For the Wright--Fisher
diffusion, $\SSS^1$ divides by eigenvalues that can come close to zero, and it
is then not bounded.

\begin{table}[t]
\centering
\small
\begin{tabular}{cc@{\hspace{8mm}}cc@{\hspace{8mm}}cc@{\hspace{8mm}}cc}
\toprule
$i$ & $\Omega_{0,i}$ & $i$ & $\Omega_{0,i}$ & $i$ & $\Omega_{0,i}$ & $i$ & $\Omega_{0,i}$ \\
\midrule
1 & 22.66 & 7 & 3.63 & 13 & 1.37 & 19 & 0.81 \\
2 & 12.64 & 8 & 3.10 & 14 & 1.21 & 20 & 0.75 \\
3 & 8.77 & 9 & 2.64 & 15 & 1.09 & 21 & 0.70 \\
4 & 6.91 & 10 & 2.16 & 16 & 0.99 & 22 & 0.65 \\
5 & 5.36 & 11 & 1.81 & 17 & 0.92 & 23 & 0.60 \\
6 & 4.42 & 12 & 1.57 & 18 & 0.86 &  &  \\
\bottomrule
\end{tabular}

\caption{Unconditional eigenvalues $\Omega_0$: averages over time of the
eigenvalues of the reduced matrix $\CC_p(t)$ measured from five-minute returns
over \anneeDebut--\anneeFin. The market mode is excluded.}
\label{fig:constrainedeigenvalues}
\end{table}

\section{Results}
\label{Mainstream}

\subsection{Largest eigenvalue of the increments}

\begin{figure}[t]
\begin{center}
\includegraphics[width=\textwidth]{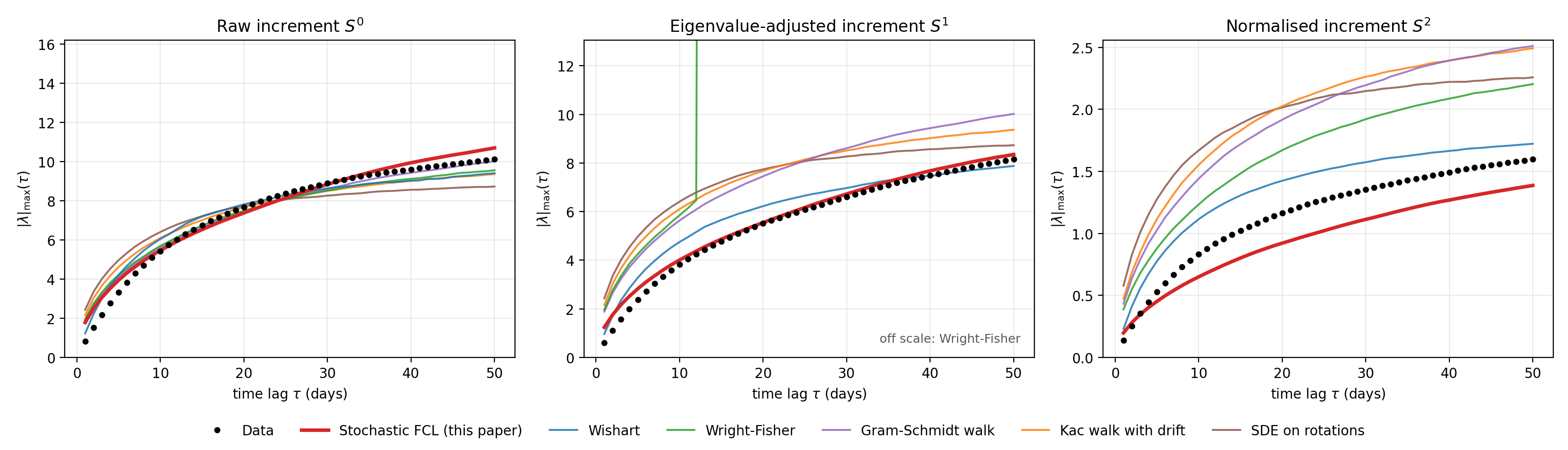}
\end{center}
\caption{Largest eigenvalue in absolute value, $\lmax(\tau)$, of the increments
of the proxy of the correlation matrix as a function of the time lag $\tau$:
measurements (dots) and calibrated models (lines). Left: raw increment
$\SSS^0$, on which the models are calibrated. Middle: increment $\SSS^1$, in
which the effect of the change of the eigenvalues is removed. Right:
normalised increment $\SSS^2$.}
\label{fig:lmax}
\end{figure}

Figure~\ref{fig:lmax} shows $\lmax(\tau)$ for the data and for the models. In
the data, the largest eigenvalue of the raw increment $\SSS^0$ reaches
$\lmaxDataSzero$ at $\tau=\lagMax$ days. For $\SSS^1$, in which the effect of
the diffusion of the eigenvalues is removed, it reaches $\lmaxDataSone$, about one fifth less: the diffusion of the eigenvalues
contributes much less than that of the eigenvectors to the diffusion of the
correlation matrix. The most likely picture is a permanent rotation of the factors that
matter for risk. For the normalised increment $\SSS^2$, it reaches
$\lmaxDataStwo$: after $\lagMax$ days, the first eigenvalue of the correlation
matrix between the portfolios that were eigenvectors, and were then
uncorrelated, is $1+\lmaxDataStwo$.

By construction, all the models reproduce the average level of $\lmax(\tau)$
for $\SSS^0$; they differ by the shape of the curve and by the other two
increments. The stochastic-FCL model gives $\lmaxFCLSzero$, $\lmaxFCLSone$ and
$\lmaxFCLStwo$ at $\tau=\lagMax$ days for $\SSS^0$, $\SSS^1$ and $\SSS^2$.
It follows the measured curves of $\SSS^0$ and $\SSS^1$ closely,
and it underestimates that of $\SSS^2$ moderately. The Wishart model is as
close for $\SSS^2$, which it overestimates slightly ($\lmaxWishartStwo$). The
Wright--Fisher diffusion and the three walks on rotation matrices, once
calibrated on $\SSS^0$, overestimate the normalised increment strongly
($\lmaxWFStwo$, $\lmaxGSStwo$, $\lmaxKacStwo$ and $\lmaxSDEStwo$ at
$\tau=\lagMax$ days). The walks on rotation matrices give the same curve for
$\SSS^1$ as for $\SSS^0$, whereas the measured one is lower.

\subsection{Distribution of the eigenvalues of the increments}

\begin{figure}[p]
\begin{center}
\includegraphics[width=\textwidth]{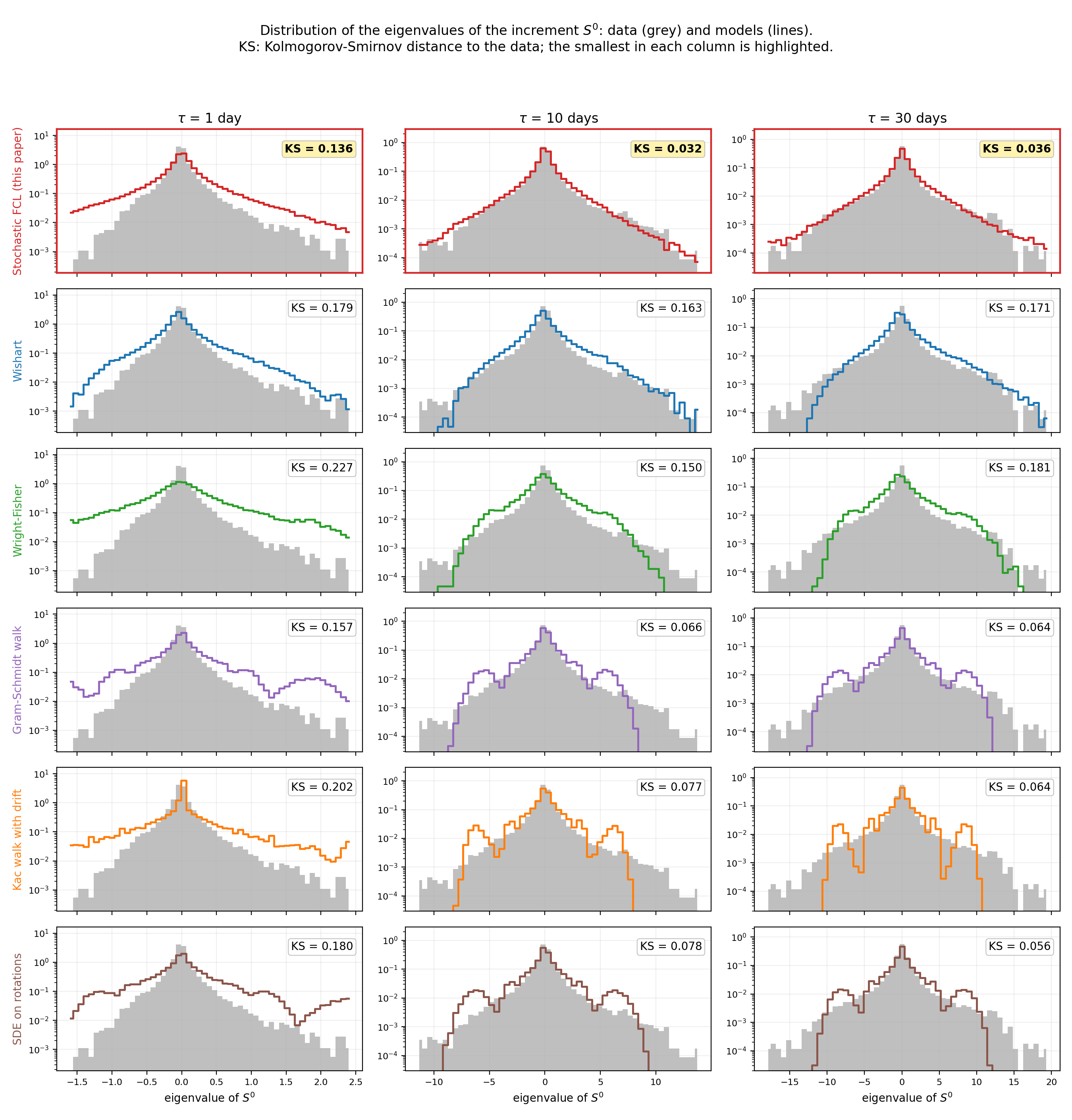}
\end{center}
\caption{Distribution $\rho_\tau(\lambda)$ of the eigenvalues of the raw
increment $\SSS^0$ for $\tau=1$, $10$ and $30$ days (columns), on a logarithmic
scale. Grey: measurements. Lines: calibrated models (rows). The
Kolmogorov--Smirnov distance between each model and the measurements is
indicated; the smallest of each column is highlighted.}
\label{fig:distS0}
\end{figure}

\begin{figure}[p]
\begin{center}
\includegraphics[width=\textwidth]{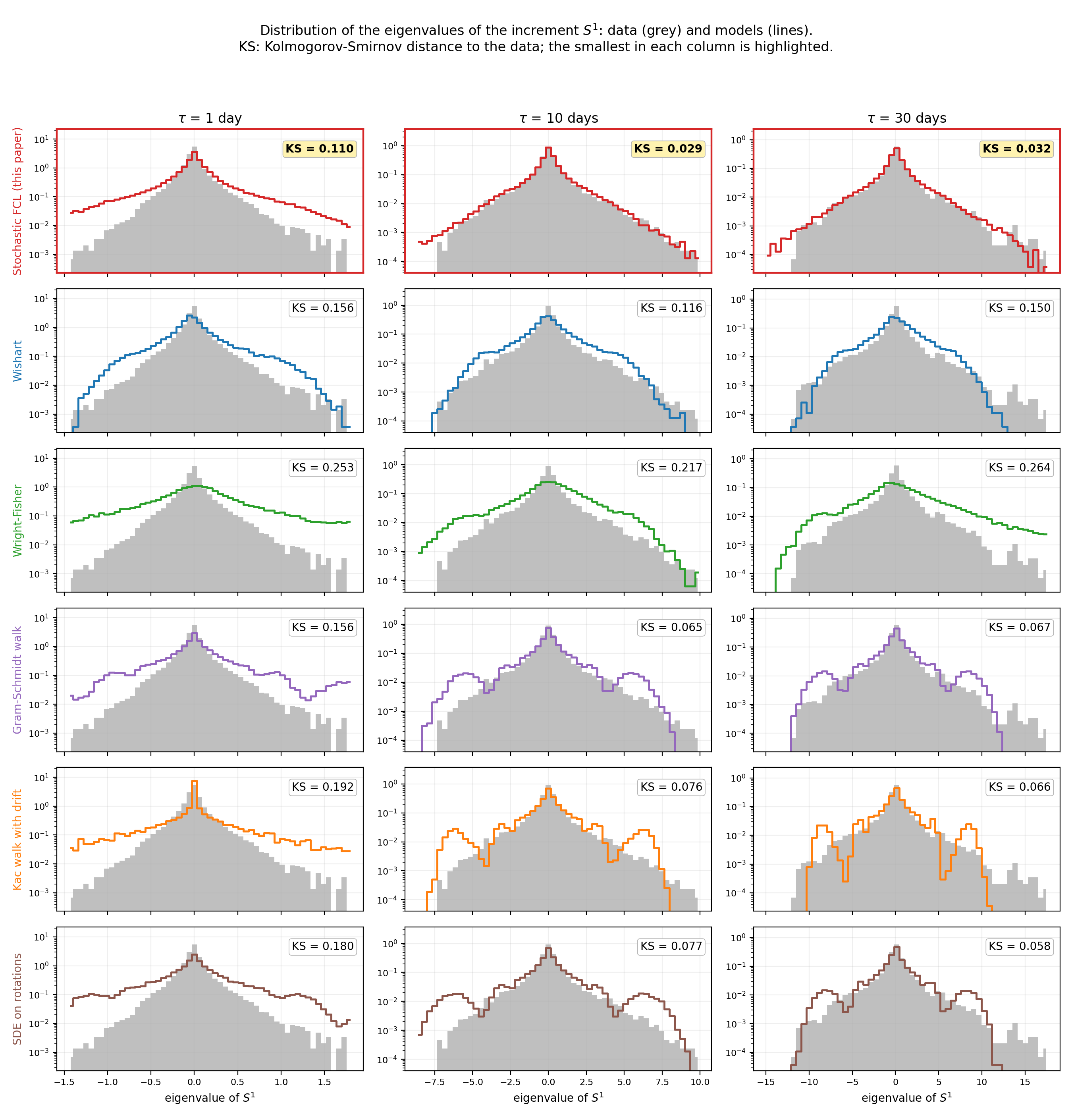}
\end{center}
\caption{Same as Fig.~\ref{fig:distS0} for the increment $\SSS^1$, in which
the effect of the change of the eigenvalues is removed.}
\label{fig:distS1}
\end{figure}

\begin{figure}[p]
\begin{center}
\includegraphics[width=\textwidth]{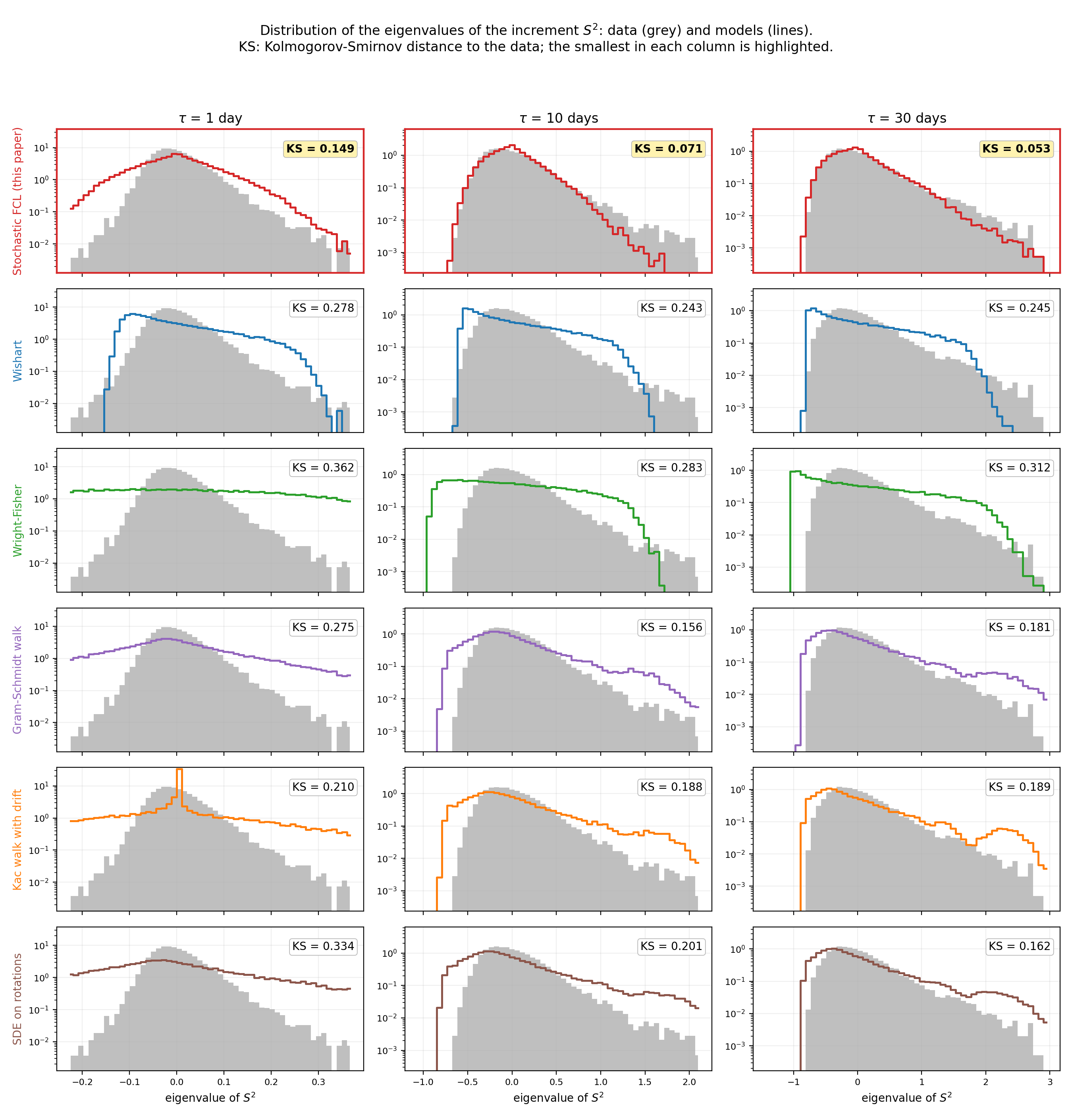}
\end{center}
\caption{Same as Fig.~\ref{fig:distS0} for the normalised increment $\SSS^2$.}
\label{fig:distS2}
\end{figure}

Figures~\ref{fig:distS0}, \ref{fig:distS1} and~\ref{fig:distS2} show the
distribution $\rho_\tau(\lambda)$ of the eigenvalues of $\SSS^0$, $\SSS^1$ and
$\SSS^2$. The three figures use a logarithmic scale, which makes the tails
visible; the same figures on a linear scale, which shows the shape of the bulk
of the distributions, are given in Appendix~\ref{morefigs}.

The measured distributions of $\SSS^0$ and $\SSS^1$ are peaked at zero and
have long tails on both sides, close to straight lines on the logarithmic
scale, i.e., close to exponential. They are very different from the semicircle
law that would be expected if the variations of the correlation matrix were
Gaussian. In the terms of Section~\ref{meaning}, the changes of the matrix are
concentrated: the effective number of directions that carry the raw increment
(Table~\ref{tab:neff}) is between 7 and 8, about one third of the $K=23$
directions and half of the value of a Gaussian matrix. It decreases slightly
when the time lag increases. The shape of the distribution is the same at
$\tau=10$ and $30$ days, with a scale that grows with $\tau$. Whether these
changes occur progressively or by jumps cannot be decided here: the daily
matrices are estimated with moving averages of five days
(Appendix~\ref{estimation}), which smooth the increments at the shortest lags.

For $\SSS^2$, in which all the eigenvectors have the same weight, the
distribution has a sharp edge on the side of the negative eigenvalues and a
long tail, also close to exponential, on the positive side. The effective
number of directions is larger, between 13 and 14, closer to the Gaussian
value: once normalised, the changes are spread over many directions, and what
distinguishes them from a Gaussian matrix is this asymmetry. Among the
portfolios that were uncorrelated, a small number of combinations become
markedly riskier than if they had remained uncorrelated, while most of the
others change little.

The stochastic-FCL model reproduces these shapes at $\tau=10$ and $30$ days,
and it gives effective numbers of directions close to the measured ones for
the three increments. At $\tau=1$ day, all the models give distributions that
are wider than the measured ones, which is consistent with the smoothing of
the measured increments by the moving averages of the estimation. The Wishart
model gives a distribution of $\SSS^2$ that is maximal at its lower edge and
has a plateau instead of a bell shape, as expected from the law of
\citet{Marchenko67}, and its tail on the positive side stops earlier than the
measured one. The Wright--Fisher diffusion gives bounded distributions without
tails, flat for $\SSS^2$. These two models give larger effective numbers of
directions than the data: their increments are more diffuse. The random walks
on rotation matrices give effective numbers of directions close to the
measured ones for $\SSS^0$, so that this statistic does not separate them from
the stochastic-FCL model. They are separated by the shape of the
distributions: for $\SSS^0$ and $\SSS^1$ they have secondary bumps on both
sides that are absent from the data, and tails that stop abruptly; for
$\SSS^2$ their tail on the positive side is too heavy.

Table~\ref{tab:neff} gives the effective number of directions of
Eq.~(\ref{neff}), averaged over the dates.

\begin{table}[t]
\centering
\footnotesize
\setlength{\tabcolsep}{4pt}
\begin{tabular}{lccccccccc}
\toprule
 & \multicolumn{3}{c}{$\boldsymbol{S}^0$} & \multicolumn{3}{c}{$\boldsymbol{S}^1$} & \multicolumn{3}{c}{$\boldsymbol{S}^2$} \\
 & $\tau=1$ & $\tau=10$ & $\tau=30$ & $\tau=1$ & $\tau=10$ & $\tau=30$ & $\tau=1$ & $\tau=10$ & $\tau=30$ \\
\midrule
Data & 8.2 & 7.6 & 7.1 & 9.2 & 8.9 & 8.1 & 14.0 & 14.0 & 13.2 \\
\midrule
Stochastic FCL & 8.3 & 8.3 & 8.3 & 8.9 & 9.1 & 9.0 & 13.9 & 13.7 & 13.3 \\
Wishart & 9.8 & 9.8 & 9.8 & 10.6 & 11.1 & 11.8 & 15.8 & 16.1 & 16.1 \\
Wright-Fisher & 10.8 & 10.9 & 10.8 & 11.0 & 12.2 & 3.4 & 16.5 & 16.5 & 16.4 \\
Gram-Schmidt walk & 8.5 & 8.5 & 8.6 & 8.5 & 8.5 & 8.6 & 13.0 & 13.0 & 12.8 \\
Kac walk with drift & 6.6 & 8.5 & 8.6 & 6.6 & 8.5 & 8.6 & 9.5 & 13.1 & 12.7 \\
SDE on rotations & 8.5 & 8.5 & 8.4 & 8.5 & 8.5 & 8.4 & 13.0 & 12.8 & 12.6 \\
\bottomrule
\end{tabular}

\caption{Effective number of directions that carry the increments,
Eq.~(\ref{neff}), averaged over the dates, for the measurements and for the
calibrated models. It is equal to $1$ when a single direction carries the
whole increment and to about $16.6$ for a Gaussian matrix of size
$K=\nbFacteurs$.}
\label{tab:neff}
\end{table}

\subsection{Summary}

\begin{figure}[t]
\begin{center}
\includegraphics[width=\textwidth]{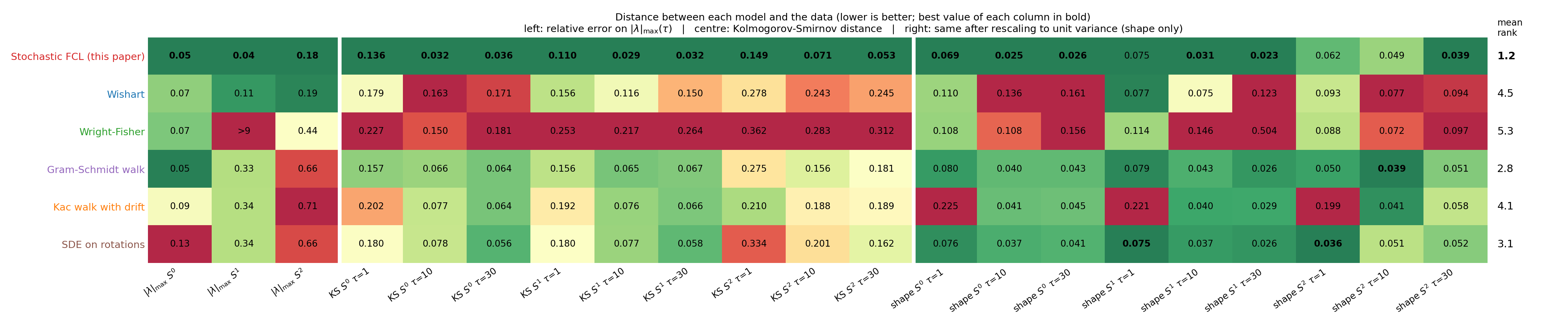}
\end{center}
\caption{Distance between each calibrated model and the measurements. Left:
relative error on $\lmax(\tau)$. Centre: Kolmogorov--Smirnov distances. Right:
same distances after rescaling the samples to unit variance, which compare the
shapes only. In each column the colour goes from green (smallest distance) to
red (largest).}
\label{fig:dashboard}
\end{figure}

Table~\ref{tab:summary} gives the distance between each model and the
measurements for the twelve criteria, and Fig.~\ref{fig:dashboard} shows them
together with the distances computed on the shapes only. The mean rank is
$\rangFCL$ for the stochastic-FCL model, $\rangWishart$ for the Wishart
model, $\rangWF$ for the Wright--Fisher diffusion, and $\rangGS$, $\rangKac$
and $\rangSDE$ for the three walks on rotation matrices. The best mean rank is
that of the \meilleurModele{} model, followed by the \secondModele{}
($\rangSecond$).

\begin{table}[t]
\centering
\footnotesize
\setlength{\tabcolsep}{3.2pt}
\resizebox{\textwidth}{!}{
\begin{tabular}{lccccccccccccc}
\toprule
 & \multicolumn{3}{c}{error on $|\lambda|_{\max}$} & \multicolumn{3}{c}{KS, $\boldsymbol{S}^0$} & \multicolumn{3}{c}{KS, $\boldsymbol{S}^1$} & \multicolumn{3}{c}{KS, $\boldsymbol{S}^2$} & mean \\
Model & $\boldsymbol{S}^0$ & $\boldsymbol{S}^1$ & $\boldsymbol{S}^2$ & $1$ & $10$ & $30$ & $1$ & $10$ & $30$ & $1$ & $10$ & $30$ & rank \\
\midrule
Stochastic FCL & \textbf{0.05} & \textbf{0.04} & \textbf{0.18} & \textbf{0.14} & \textbf{0.03} & \textbf{0.04} & \textbf{0.11} & \textbf{0.03} & \textbf{0.03} & \textbf{0.15} & \textbf{0.07} & \textbf{0.05} & \textbf{1.2} \\
Wishart & 0.07 & 0.11 & 0.19 & 0.18 & 0.16 & 0.17 & 0.16 & 0.12 & 0.15 & 0.28 & 0.24 & 0.25 & 4.5 \\
Wright-Fisher & 0.07 & $>$9 & 0.44 & 0.23 & 0.15 & 0.18 & 0.25 & 0.22 & 0.26 & 0.36 & 0.28 & 0.31 & 5.3 \\
Gram-Schmidt walk & 0.05 & 0.33 & 0.66 & 0.16 & 0.07 & 0.06 & 0.16 & 0.07 & 0.07 & 0.28 & 0.16 & 0.18 & 2.8 \\
Kac walk with drift & 0.09 & 0.34 & 0.71 & 0.20 & 0.08 & 0.06 & 0.19 & 0.08 & 0.07 & 0.21 & 0.19 & 0.19 & 4.1 \\
SDE on rotations & 0.13 & 0.34 & 0.66 & 0.18 & 0.08 & 0.06 & 0.18 & 0.08 & 0.06 & 0.33 & 0.20 & 0.16 & 3.1 \\
\bottomrule
\end{tabular}
}
\caption{Distance between each calibrated model and the measurements (lower is
better; the best value of each column is in bold). Error on $\lmax(\tau)$:
root mean square difference between the simulated and measured curves, divided
by the average of the measured curve. KS: Kolmogorov--Smirnov distance between
the simulated and measured distributions of the eigenvalues of the increments,
for $\tau=1$, $10$ and $30$ days. ``$>$9'' indicates a distance that is not
bounded, the increment $\SSS^1$ of the Wright--Fisher diffusion dividing by
eigenvalues close to zero. The mean rank also includes the nine distances
computed after rescaling the samples to unit variance
(Fig.~\ref{fig:dashboard}).}
\label{tab:summary}
\end{table}

\section{Conclusion}

The diffusion of the correlation matrix of stock returns is hidden by
measurement noise. Five-minute returns and the reduction of the matrix from
500 stocks to 24 risk factors make it possible to measure two patterns of
this diffusion: the largest eigenvalue of the increments of the matrix as a
function of the time lag, and the distribution of their eigenvalues, which
has heavy tails at all the time lags considered.

We have compared six models of the diffusion of the matrix. Each of them was
calibrated on a single parameter and on the same number, the average of the
largest eigenvalue of the raw increments, and judged on what was not used in
the calibration: the shape of this curve, the normalised increments and the
distributions of the eigenvalues, with the Kolmogorov--Smirnov distance as a
criterion. The measured increments are concentrated: their
eigenvalues are peaked at zero with close to exponential tails, and the raw
increments are carried by about one third of the directions, half of what a
Gaussian matrix would give. The standard models do not reproduce these
patterns. A Wishart
process gives distributions with a sharp edge and a plateau instead of a bell
shape. The Wright--Fisher diffusion gives increments without tails, and it cannot
give at the same time increments as large as the measured ones and normalised
increments that follow the semicircle law. Random walks on rotation matrices
give secondary bumps, cannot distinguish the raw increments from those
corrected for the eigenvalues, and overestimate the normalised increments. The model in which only the volatilities of
non-orthogonal risk factors are stochastic is the closest to the measurements
on almost all the criteria. Its equation is that of a
multivariate stochastic volatility model with constant correlations, applied
to the factors instead of the assets. In this model the eigenvectors of the
matrix are invested in the risk factors that are currently the most volatile,
and they diffuse because these factors keep changing.

The study has limitations. The measurements cover one market and
\anneeDebut--\anneeFin, and time lags up to \lagMax{} days. Each model has a
single calibrated parameter, the others being fixed by hand: a model could do
better with a different choice of its fixed parameters. The relaxation time
of the stochastic-FCL model was not optimised either, and the variograms of
Fig.~\ref{fig:RegVarRho} suggest a shorter one. The daily matrices are
estimated with moving averages of five days, so that the increments at the
shortest time lags are smoothed in the data and not in the simulations. The alternative
models were simulated with simple discretisation schemes. A formal statistical test of the
differences between the models, and an estimation of their parameters, are left for future work.

\section*{Data availability}
The daily matrices $\hh(t)$ and $\gam(t)$ and the code used in this paper are
available from the author on reasonable request.

\section*{Acknowledgements}
This paper builds on Chapter~5 of the doctoral thesis of the author, written
with Stanislav Kuperstein \citep{Valeyre19ch5}, to whom the walks on rotation
matrices of Appendix~\ref{randomw} are due.

\section*{Disclosure of interest}
The author reports there are no competing interests to declare.

\section*{Funding}
No funding was received.

\section*{Declaration of generative AI use}
Generative AI was used in the preparation of this manuscript, not in the
research itself. Claude Fable 5.1 (Anthropic) was used as a reviewer: to
challenge the arguments and the interpretation of the results, to check the
consistency of the text and of the notation, and to correct the English. All
the measurements, simulations, figures and tables were produced by the author
with his own code, and the author has reviewed every suggestion of the tool
and takes full responsibility for the content of the manuscript.

\appendix

\section{Normalised variogram}
\label{vario}

The normalised variogram of a series $s_i(t)$, here the daily FCL of factor
$i$, compares the variance of its variation over a time scale $\tau$ with the
variance of its variation over a reference time scale $\tau_0$
\citep{Grebenkov14}:
\begin{equation}
\label{variogram}
V_{i}(\tau)=\frac{\mathrm{Var}\left[s_i(u)-s_i(u-\tau)\right]}
{(\tau/\tau_0)\;\mathrm{Var}\left[s_i(u)-s_i(u-\tau_0)\right]} ,
\end{equation}
where $\mathrm{Var}$ is the empirical variance over the sample. It is equal to
$1$ for $\tau=\tau_0$, and it remains equal to $1$ for a random walk. We take
$\tau_0=5$ days, the period of the moving averages with which the FCL are
estimated (Appendix~\ref{estimation}): the variations over shorter time scales
are smoothed by these filters. For an Ornstein--Uhlenbeck process with
relaxation time $1/\alpha$, observed without filter,
\begin{equation}
V(\tau)=\frac{\tau_0\left(1-e^{-\alpha\tau}\right)}{\tau\left(1-e^{-\alpha\tau_0}\right)} .
\end{equation}
The moving averages of the estimation reduce the variance of the variations
over $\tau_0$ more than that of the variations over longer time scales, so
that the variogram of a filtered process first rises above $1$ before it
decreases.

\section{Estimation of $\hh(t)$ and $\gam(t)$ from five-minute returns}
\label{estimation}

The matrices $\hh(t)$ and $\gam(t)$ are estimated for each trading day $t$ with
the procedure of \citet{Valeyre19}, which we recall here. It relies on
exponential moving averages (EMA) with a common parameter $\alpha_C$,
$\alpha_C^{-1}=5$ days.

The products of the five-minute returns $r_i$ of the stocks are first filtered
by two successive EMA, the first one at the frequency of the returns and the
second one at the daily frequency:
\begin{eqnarray}
\mathcal{E}_{ij}\left(t+5\,\mathrm{min}\right) &=& \left(1-\frac{\alpha_C}{72}\right)\mathcal{E}_{ij}(t)+\alpha_C\, r_i(t)\,r_j(t) , \\
\widetilde{\mathcal{E}}_{ij}\left(t+1\,\mathrm{day}\right) &=& \left(1-\alpha_C\right)\widetilde{\mathcal{E}}_{ij}(t)+\alpha_C\, \mathcal{E}_{ij}(t) ,
\end{eqnarray}
where $72$ is the average number of five-minute returns in a trading day. The
period of five days is chosen because of the intraday and weekly patterns of
the volatility of returns. The filtered products are then projected on the
factors. With $\omega_{ai}(t)$ the weight of stock $i$ in the maximum-variance
portfolio of factor $a$,
\begin{equation}
\mathcal{E}^{h}_{ab}(t)=\sum_{i,j=1}^{N}\omega_{ai}(t)\,\widetilde{\mathcal{E}}_{ij}(t)\,\omega_{bj}(t) ,
\qquad
\mathcal{E}^{\gamma}_{ab}(t)=\sum_{i=1}^{N}\omega_{ai}(t)\,\widetilde{\mathcal{E}}_{ii}(t)\,\omega_{bi}(t) ,
\end{equation}
the weights being assumed to vary slowly compared with the returns. A third
EMA is applied at the daily frequency,
\begin{equation}
\widetilde{\mathcal{E}}^{h}_{ab}\left(t+1\,\mathrm{day}\right)=\left(1-\alpha_C\right)\widetilde{\mathcal{E}}^{h}_{ab}(t)+\alpha_C\,\mathcal{E}^{h}_{ab}(t) ,
\end{equation}
and similarly for $\widetilde{\mathcal{E}}^{\gamma}_{ab}$. Finally,
\begin{equation}
h_{ab}(t)=\frac{\widetilde{\mathcal{E}}^{h}_{ab}(t)}{\sqrt{\widetilde{\mathcal{E}}^{\gamma}_{aa}(t)\,\widetilde{\mathcal{E}}^{\gamma}_{bb}(t)}} ,
\qquad
\gamma_{ab}(t)=\frac{\widetilde{\mathcal{E}}^{\gamma}_{ab}(t)}{\sqrt{\widetilde{\mathcal{E}}^{\gamma}_{aa}(t)\,\widetilde{\mathcal{E}}^{\gamma}_{bb}(t)}} ,
\end{equation}
so that $\gamma_{aa}(t)=1$ and $h_{aa}(t)$ is the FCL of factor $a$ on day
$t$. The reduced matrix of day $t$ follows from Eq.~(\ref{Creduit}).

These are daily, conditional estimates: the sample is never averaged, and the
increments $\SSS(t,\tau)$ of Section~\ref{patternspe} compare the matrix of day
$t+\tau$ with that of day $t$. Because of the moving averages, the matrices of
two days separated by less than about one week are estimated from overlapping
sets of returns; the increments over such short time lags are therefore
smoothed by the filters, which should be kept in mind when they are compared
with the increments of simulated matrices.

\section{Simulation of the stochastic-FCL model}
\label{Csim}

The unconditional matrix $\CC_{p0}$ of Eq.~(\ref{model}) is the average, over
the days of the sample, of the measured daily matrices $\CC_p(t)$. The processes $x_i$ are
simulated with a daily time step,
\begin{equation}
x_i(t+1)=(1-\alpha)\,x_i(t)+\sigma\,\varepsilon_i(t) ,
\end{equation}
where the $\varepsilon_i(t)$ are independent standard normal variables and
$x_i(0)$ is drawn from the stationary law, of variance $\sigma^2/(2\alpha)$.
A series of $\longueurFCL$ days is simulated, and the matrices
$\CC^{\mathrm{sim}}_p(t)$ are analysed with the procedure applied to the data:
diagonalisation at each date, and computation of $\SSS^0$, $\SSS^1$ and
$\SSS^2$ for all the pairs of dates separated by $\tau=1,\ldots,\lagMax$ days.
The relaxation time is fixed to $1/\alpha=\relaxFCL$ days and $\sigma$ is
calibrated as described in Section~\ref{protocol}.

\section{Alternative models}
\label{altmodels}

Each alternative model is simulated on independent paths indexed by
$t=1,\ldots,\nbChemins$. A path starts at $\tau=0$ from the diagonal matrix
$\Omega_0$ of the unconditional eigenvalues, so that the initial eigenvectors
are the vectors of the canonical basis, and gives a matrix
$\boldsymbol{P}(t,\tau)$ for $\tau=1,\ldots,\lagMax$ days. The increments are
\begin{equation}
\label{eq:incsim}
\SSS^{0\,\mathrm{sim}}(t,\tau)=\boldsymbol{P}(t,\tau)-\Omega_0 ,
\qquad
\SSS^{2\,\mathrm{sim}}(t,\tau)=\CorrCov\left[\boldsymbol{P}(t,\tau)\right]-\Id ,
\end{equation}
and $\SSS^{1\,\mathrm{sim}}$ is given by Eq.~(\ref{measure2}), with the
eigenvalues of $\boldsymbol{P}(t,\tau)$ in the role of $\Omega(t+\tau)$.

\subsection{Wishart process}

The Wishart process describes the covariance between the portfolios that were
eigenvectors at the initial time:
\begin{equation}
\label{modelWishart}
\boldsymbol{P}(t,\tau)=\Omega_0^{\frac{1}{2}}\;
\frac{\Id+\sigma^2\, \boldsymbol{B}_t^{\mathrm{T}}(\tau)\, \boldsymbol{B}_t(\tau)}{1+\sigma^2\tau L}\;
\Omega_0^{\frac{1}{2}} ,
\end{equation}
where $\boldsymbol{B}_t(\tau)$ is an $L\times K$ matrix of independent
Brownian motions. This is the dynamics that would result from the statistical
error of the measurement alone, as in \citet{Allez12}; as a model of the
diffusion of the population eigenvectors it is not natural, but it is the
standard reference. We take $L=30$, and $\sigma$ is calibrated.

\subsection{Wright--Fisher diffusion with mean reversion}

The mean-reverting correlation process of \citet{Ahdida13} is the solution of
\begin{equation}
\label{modelAlfonsi}
\begin{split}
\mathrm{d}\boldsymbol{A} =\; & \left[\kappa(\boldsymbol{c}-\boldsymbol{A})+(\boldsymbol{c}-\boldsymbol{A})\kappa\right]\mathrm{d}u \\
& +\sum_{n=1}^{K} a_n\left[\sqrt{\boldsymbol{A}-\boldsymbol{A}\boldsymbol{e}_n\boldsymbol{A}}\;\mathrm{d}\boldsymbol{W}\,\boldsymbol{e}_n
+\boldsymbol{e}_n\,\mathrm{d}\boldsymbol{W}^{\mathrm{T}}\sqrt{\boldsymbol{A}-\boldsymbol{A}\boldsymbol{e}_n\boldsymbol{A}}\,\right] ,
\end{split}
\end{equation}
where $\boldsymbol{W}$ is a $K\times K$ matrix of independent Brownian
motions and $\boldsymbol{e}_n$ the matrix whose only non-zero element is a
$1$ at position $(n,n)$. Each off-diagonal element of $\boldsymbol{A}$ follows
a Wright--Fisher diffusion. We take $\kappa=k\,\Id$, $a_n=a$ and a mean
$\boldsymbol{c}=\Id$, start from $\boldsymbol{A}=\Id$, and set
$\boldsymbol{P}(t,\tau)=\Omega_0^{\frac{1}{2}}\boldsymbol{A}(t,\tau)\,
\Omega_0^{\frac{1}{2}}$, so that $\SSS^{2\,\mathrm{sim}}=\boldsymbol{A}-\Id$.
The equation is simulated with the corrected Euler scheme of \citet{Ahdida13}
(their Eqs.~(39) and~(40)), with four steps per day: after each Euler step,
the negative eigenvalues of the matrix are set to zero and its diagonal is
brought back to $1$.

\citet{Ahdida13} prove that the process exists when
$\kappa\boldsymbol{c}+\boldsymbol{c}\kappa-(K-2)a^2$ is positive semidefinite
(their condition (3)), i.e., here, when $k\ge (K-2)a^2/2$. We write
$k=r\,(K-2)a^2/2$ with $r\ge 1$. The ratio $r$ sets the size of the
correlations at equilibrium, whose standard deviation is
$1/\sqrt{r(K-2)+1}$, and Table~\ref{tab:wf} shows that it governs a trade-off.
For large $r$ the correlations stay small, the eigenvalues of
$\SSS^{2\,\mathrm{sim}}$ follow the semicircle law, but the raw increments are
several times smaller than the measured ones. For $r$ close to $1$ the raw
increments can be as large as the measured ones, but the eigenvalues of
$\SSS^{2\,\mathrm{sim}}$ reach the bound $-1$ and their distribution is
strongly asymmetric. No admissible value of $r$ gives both. We take $r=1$,
i.e., $(k,a)=(\kWF,\aWF)$, which allows the largest increments; the calibrated
parameter is the time $u$ of the process that elapses in one day.

\begin{table}[t]
\centering
\footnotesize
\setlength{\tabcolsep}{4pt}
\begin{tabular}{cccccc}
\toprule
$r$ & s.d. of correlations & eigenvalues of $\boldsymbol{S}^2$ & skewness & distance to & $|\lambda|_{\max}$ of $\boldsymbol{S}^0$ \\
 & & (min; max) & & semicircle & \\
\midrule
1 & 0.210 & $-1.00$; $3.38$ & 0.94 & 0.192 & 10.1 \\
1.5 & 0.178 & $-1.00$; $2.69$ & 0.79 & 0.142 & 8.4 \\
3 & 0.127 & $-0.91$; $1.85$ & 0.56 & 0.085 & 5.8 \\
6 & 0.090 & $-0.74$; $1.23$ & 0.40 & 0.054 & 4.1 \\
13 & 0.061 & $-0.55$; $0.79$ & 0.27 & 0.033 & 2.8 \\
30 & 0.040 & $-0.39$; $0.50$ & 0.18 & 0.024 & 1.8 \\
\midrule
Data, $\tau=50$ days & & & & & 10.1 \\
\bottomrule
\end{tabular}

\caption{Mean-reverting correlation process of \citet{Ahdida13} at
equilibrium, with a mean equal to the identity, as a function of the ratio
$r=2k/((K-2)a^2)$; the process exists for $r\ge 1$. Standard deviation of the
correlations; smallest and largest eigenvalues of $\SSS^2=\boldsymbol{A}-\Id$,
their skewness and their Kolmogorov--Smirnov distance to the semicircle law;
largest eigenvalue in absolute value of
$\SSS^0=\Omega_0^{\frac{1}{2}}(\boldsymbol{A}-\Id)\,\Omega_0^{\frac{1}{2}}$,
to be compared with the measured value at $\tau=\lagMax$ days.}
\label{tab:wf}
\end{table}

\subsection{Mean-reverting random walks on rotation matrices}
\label{randomw}

A random walk on the set of rotation matrices describes directly the
diffusion of the eigenvectors. A rotation matrix $\OO(t,\tau)$ is simulated
from $\OO(t,0)=\Id$, and
\begin{equation}
\boldsymbol{P}(t,\tau)=\OO^{\mathrm{T}}(t,\tau)\,\Omega_0\, \OO(t,\tau) .
\end{equation}
Three walks that do not move too far from the identity, introduced in
\citet{Valeyre19ch5}, are considered.

\paragraph{Walk based on the Gram--Schmidt orthogonalisation} Let
$GS(\boldsymbol{V})$ denote the Gram--Schmidt orthogonalisation and
normalisation of the rows of a square matrix $\boldsymbol{V}$, implemented so
that it does not permute rows and columns. The walk is
\begin{equation}
\label{eq:GS}
\OO(\tau+1) = GS \left[ \OO(\tau) + \mu\, \Id + \epsilon\, \boldsymbol{W}  \right] ,
\end{equation}
where $\boldsymbol{W}$ is a $K \times K$ matrix of independent standard normal
variables, $\mu$ the drift towards the identity and $\epsilon$ the amplitude
of the noise. We take $\mu=0.01$, and $\epsilon$ is calibrated.

\paragraph{Walk based on the Kac walk} The diffusion is modelled by a sequence
of rotations of two rows $i$ and $j$ chosen at random,
\begin{equation}
\left( \begin{array}{c} \OO_i \\ \OO_j \end{array} \right) \rightarrow
\left( \begin{array}{cc} \cos\theta & -\sin\theta \\ \sin\theta & \cos\theta \end{array} \right)
\left( \begin{array}{c} \OO_i \\ \OO_j \end{array} \right) ,
\end{equation}
with an angle $\pm\theta$ of random sign. In terms of the columns of $\OO$
this is the walk of \citet{Kac1959}, which has no mean reversion. To introduce
a drift, the matrix is rotated back towards the identity: one selects the row
$i$ for which $\left\vert O_{ii} - 1 \right\vert$ is maximal, then the column
$j$ with the largest $\left\vert O_{ij} - O_{ji} \right\vert$, and one rotates
the rows $i$ and $j$ by a fraction $g$ of the angle that brings this part of
$\OO$ as close as possible to the identity, i.e., that maximises
$O_{ii}+O_{jj}$. Each day consists of 15 random rotations followed by 10 such
reversions, with $g=0.2$; the angle $\theta$ is calibrated.

\paragraph{A stochastic differential equation} The walks above are not
described by a well-defined stochastic differential equation. One proposal is
\begin{equation}
\label{eq:SDE}
\mathrm{d} \OO = \mu \left( \OO^{\mathrm{T}} - \OO  \right)\mathrm{d}t + \epsilon\, \mathrm{d}\boldsymbol{A} ,
\end{equation}
where $\boldsymbol{A}$ is a matrix of antisymmetric Brownian motions. The
right-hand side is antisymmetric, so that $\OO$ remains orthonormal for
infinitesimal steps. To our knowledge this process has not been studied in the
literature. For $\epsilon=0$ the matrix drifts towards the set of symmetric
rotation matrices, which have eigenvalues $\pm 1$; starting from the identity
with a small noise, it stays close to the identity. The equation is simulated
with an Euler scheme with five steps per day, the matrix being orthonormalised
again after each step. We take $\mu=0.02$ per day, and $\epsilon$ is
calibrated.

\subsection{Stochastic eigenvalues with fixed eigenvectors}
\label{sec:fixed}

In the classical model, the eigenvalues of the matrix, instead of the FCL,
are stochastic, and the eigenvectors are fixed, as in the orthogonal GARCH
model of \citet{Alexander01} or in the common principal component model of
\citet{Flury84}. The eigenvectors do not diffuse: $\SSS^1$ and $\SSS^2$ vanish
identically, and $\SSS^0$ is diagonal. Such a model cannot reproduce the
measurements, whatever its parameters, and it is not included in the
comparison.

\section{Additional figures}
\label{morefigs}

\begin{figure}[p]
\begin{center}
\includegraphics[width=\textwidth]{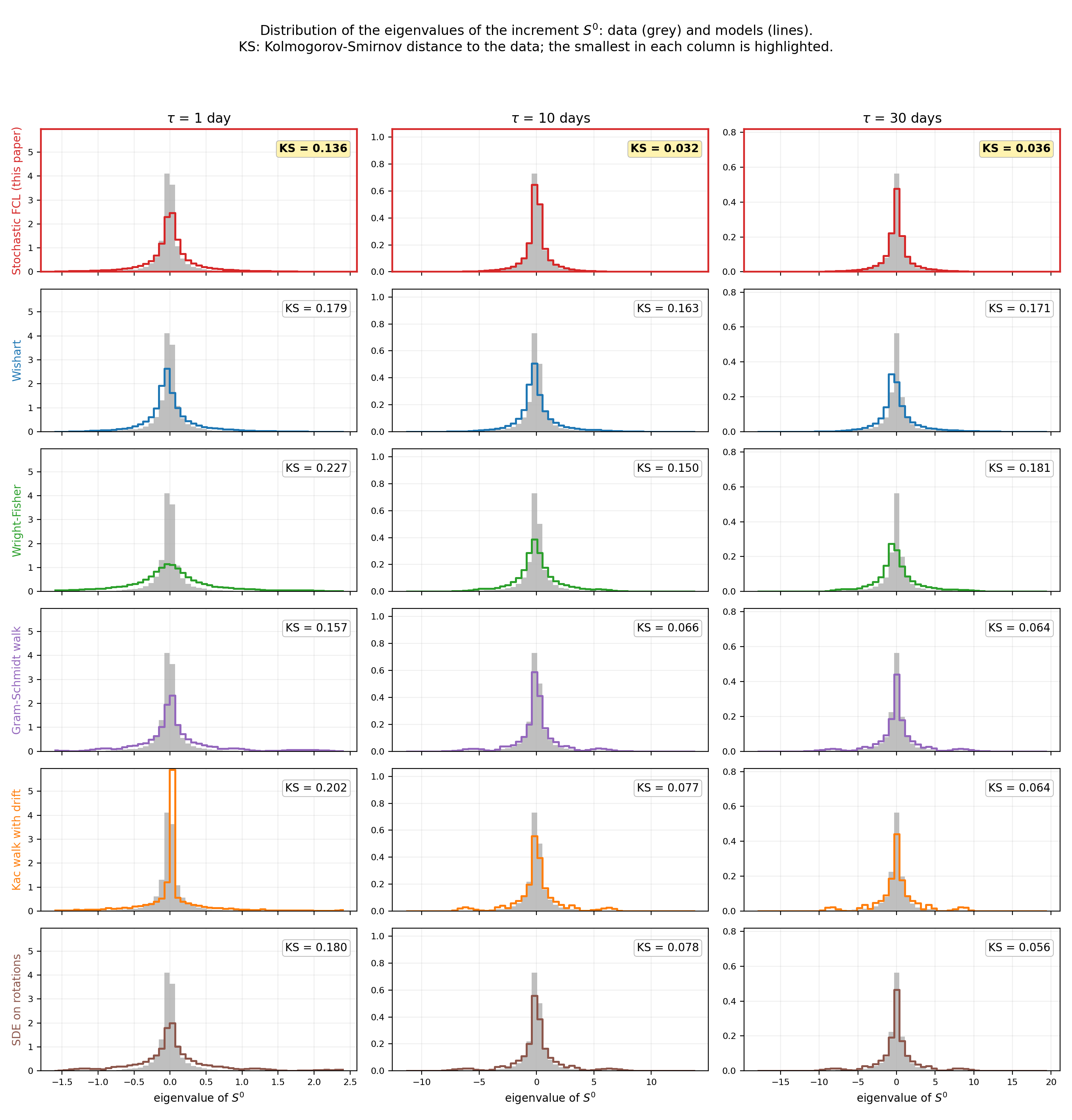}
\end{center}
\caption{Same as Fig.~\ref{fig:distS0}, on a linear scale.}
\label{fig:distS0lin}
\end{figure}

\begin{figure}[p]
\begin{center}
\includegraphics[width=\textwidth]{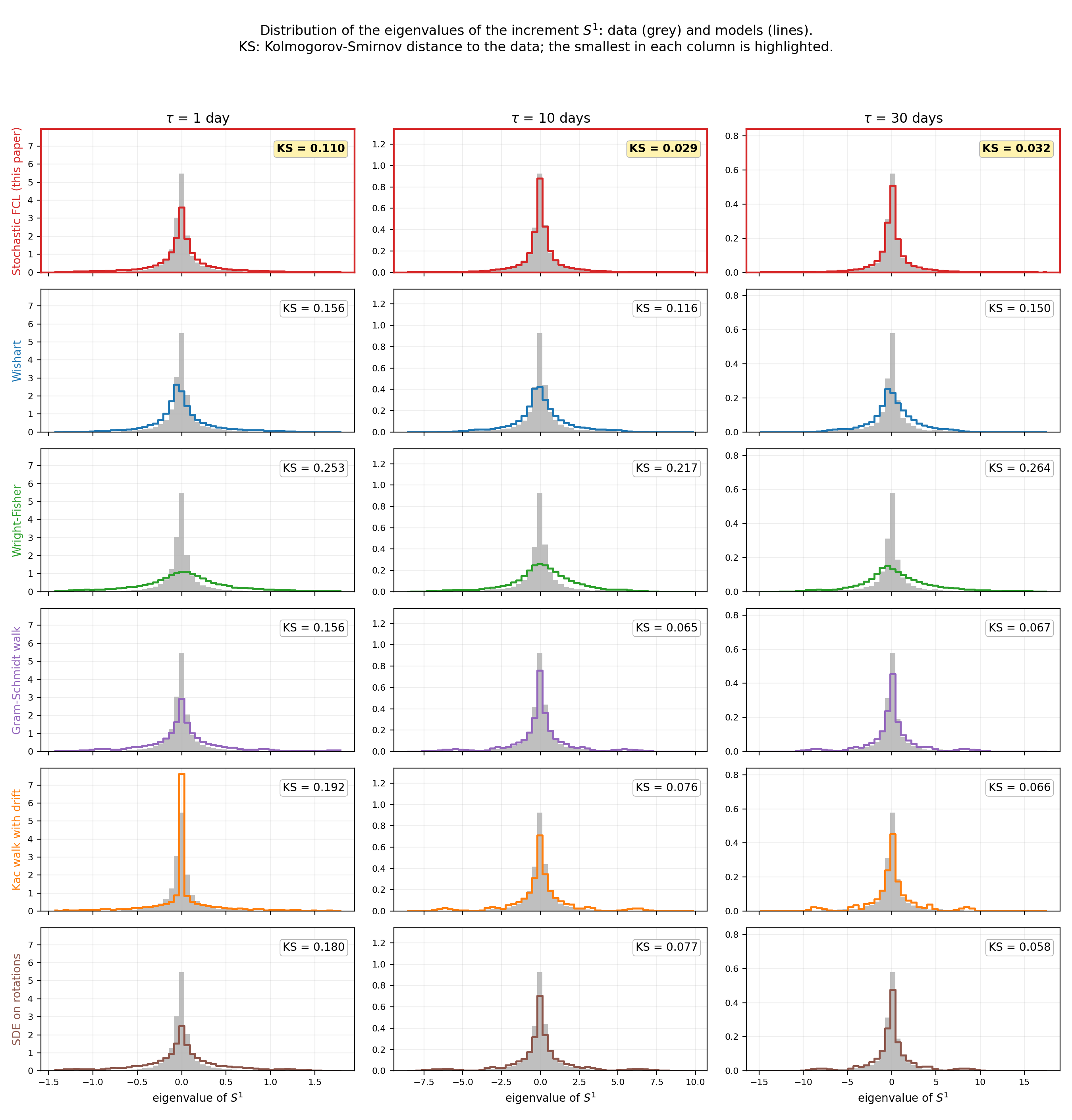}
\end{center}
\caption{Same as Fig.~\ref{fig:distS1}, on a linear scale.}
\label{fig:distS1lin}
\end{figure}

\begin{figure}[p]
\begin{center}
\includegraphics[width=\textwidth]{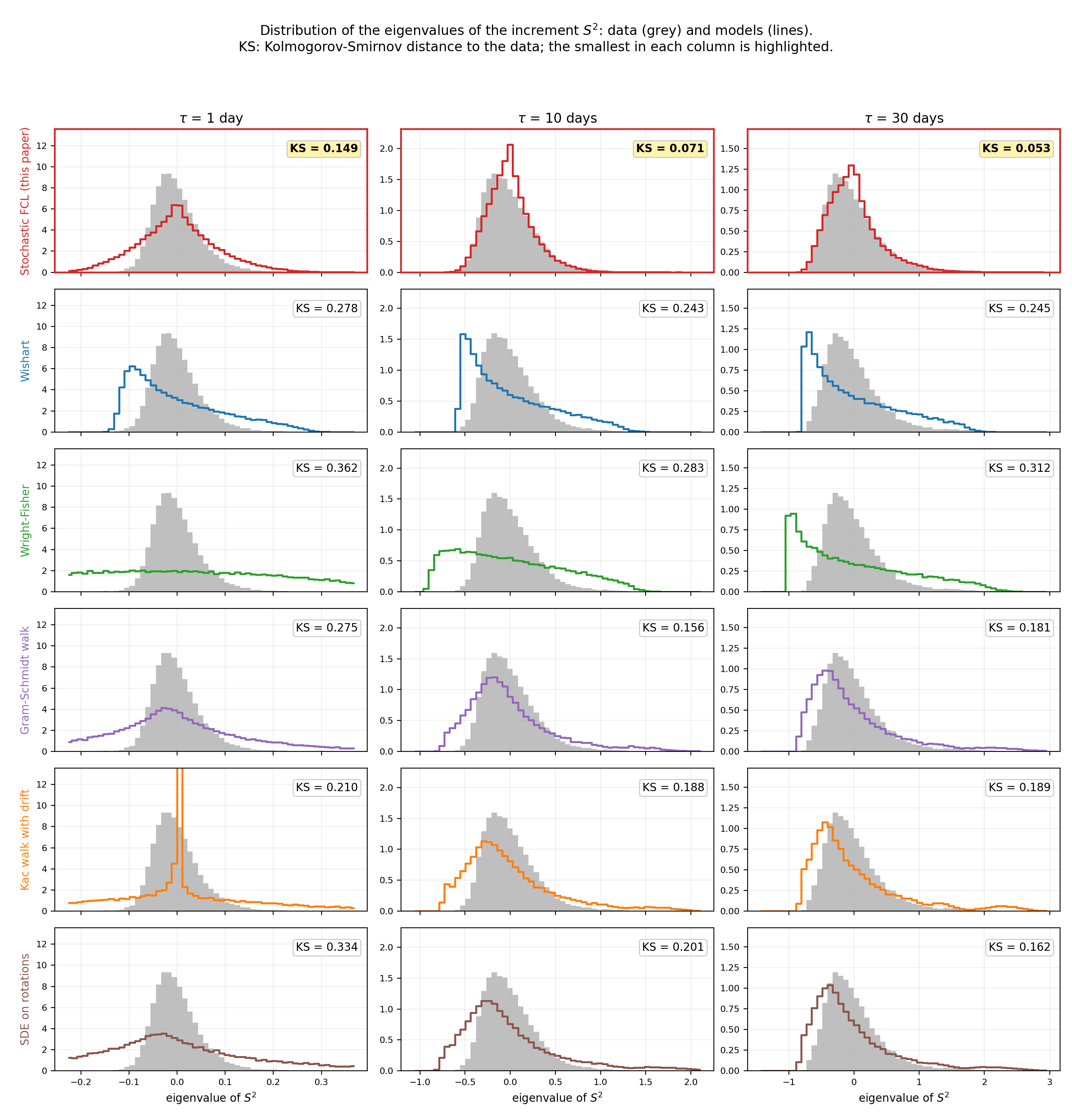}
\end{center}
\caption{Same as Fig.~\ref{fig:distS2}, on a linear scale.}
\label{fig:distS2lin}
\end{figure}


\end{document}